\documentclass[final,5p,times,twocolumn,sort&compress]{elsarticle}
\usepackage{amssymb,amsmath,amsfonts}
\usepackage{yfonts}
\usepackage[dvipsnames]{xcolor}
\usepackage{float}
\usepackage{braket}

\newcommand{\nn}{\nonumber}

\newcommand{\p}{\partial}
\newcommand{\dd}{\mathrm{d}}

\newcommand{\op}{\operatorname}

\newcommand{\f}[2]{\frac{#1}{#2}}
\newcommand{\s}{\mathfrak{s}}

\begin{document}

\begin{frontmatter}

\title{Recent Developments in Spin Hydrodynamics}

\author[uj,hu]{Zbigniew Drogosz}
\affiliation[uj]{organization={Institute of Theoretical Physics, Jagiellonian University},
             city={Kraków},
             postcode={PL-30-348},
             country={POLAND}}

 \affiliation[hu]{organization={International Institute for Sustainability with Knotted Chiral Meta Matter (WPI-SKCM$^{\; 2}$), Hiroshima University},
             addressline={1-3-1 Kagamiyama},
             city={Higashi-Hiroshima},
             postcode={Hiroshima 739-8531},
             country={JAPAN}}

\begin{abstract}
We discuss spin hydrodynamics within two related approaches, focusing on the most recent developments, including the impact of high-order terms in an expansion in spin polarization, introduction of a spin--orbit interaction through dissipation in the spin sector, and extension of the framework to describe particles with spin one.
\end{abstract}


\end{frontmatter}

\section{Introduction}
\label{sec:introduction}

Spin hydrodynamics is being developed to explain the spin polarization and alignment effects
in relativistic heavy-ion experiments
\cite{Liang:2004ph, Liang:2004xn, STAR:2017ckg, STAR:2018gyt, STAR:2019erd, ALICE:2019aid,Niida:2024ntm}.
There has been considerable interest in constructing a theory that would describe those phenomena
\cite{Becattini:2009wh,Florkowski:2017ruc,Florkowski:2017dyn,Montenegro:2017rbu,Weickgenannt:2019dks, Montenegro:2020paq,Bhadury:2020puc, Li:2020eon, Hattori:2019lfp, Fukushima:2020ucl,Shi:2020htn, Weickgenannt:2020aaf,Weickgenannt:2021cuo, Becattini:2021iol,  Hu:2021pwh, Bhadury:2022ulr, Weickgenannt:2022zxs, Weickgenannt:2023nge, Wagner:2024fhf, Banerjee:2024xnd, Bhadury:2024ckc,  Biswas:2023qsw, Xie:2023gbo, Palermo:2024tza, Daher:2024ixz, Ren:2024pur, Daher:2024bah,Fang:2025aig, Abboud:2025shb}.

The method pursued is to include spin degrees of freedom in relativistic hydrodynamics, itself an essential tool in interpretation of experimental data \cite{Ollitrault:2007du, Florkowski:2010zz, Gale:2013da, Jaiswal:2016hex}. The discipline has witnessed significant progress since the previous reviews \cite{Huang:2024ffg,Florkowski:2024cif,Bhadury:2025dzh}, and the following sections will serve as an update on the recent results within one of the frameworks currently being delevoped.

\emph{Conventions and notation:} We use the mostly-minuses metric tensor convention \mbox{$g^{\mu\nu} = \operatorname{diag}(+1,-1,-1,-1)$}, natural units \mbox{$\hbar = c = k_B =1$}, and the Levi-Civita symbol \mbox{$\epsilon^{0123} = -\epsilon_{0123} = 1$}.

\section{Perfect spin hydrodynamics}

\subsection{Classical spin description}\label{sec:classical}

The first approach is based on classical kinetic theory and extends the phase space of the particle ($+$) and antiparticle ($-$) distribution functions to include internal angular momentum $s^{\mu \nu} = (1/m)\epsilon^{\alpha \beta \mu \nu} p_\alpha s_\beta$, where $s_\beta$ is the spin vector (orthogonal to the four-momentum) \cite{Drogosz:2024gzv}:
\begin{equation}\label{eq:FDdistribution}
f_{\rm eq}^\pm (x,p,s) = \left[ \exp \left( \mp \xi(x) + p^\mu \beta_\mu (x) - \frac{1}{2} \omega_{\mu\nu}(x) s^{\mu\nu} \right) + 1 \right] ^{-1},
\end{equation}
with $\xi \!\equiv\! \mu/T$ and $\beta^\mu \!\equiv\! u^\mu/T$, $u^\mu$ being the flow, $T$ temperature and $\mu$ the baryon chemical potential. The spin polarization tensor $\omega_{\mu \nu} \!\equiv\! \Omega_{\mu \nu}/T$ is a set of Lagrange multipliers analogous to $\xi$ and $\beta_\mu$ but corresponding to the spin chemical potential $\Omega_{\mu \nu}$.

The macroscopic tensors---the baryon current $N^\mu_{\rm eq}$, the energy--momentum tensor $T^{\mu\nu}_{\rm eq}$, and the spin tensor $S^{\lambda \mu \nu}_{\rm eq}$---are obtained by computing moments of the distribution functions $f_{\rm eq}^\pm$. They can be expressed compactly through a single scalar generating function \footnote{Equation (\ref{eq:gen}) is the Boltzmann approximation; see \cite{Bhadury:2025wuh} for the Fermi--Dirac version.}
\begin{equation}\label{eq:gen}
\chi_{\rm cl}(x) = 2 \int \dd P \op{cosh} \xi \int \dd S \, \exp \left(-p^\mu \beta_\mu + \frac12 \omega_{\mu\nu}s^{\mu\nu} \right),
\end{equation}
where $\dd P = \frac{\dd^3 p}{(2 \pi)^3 p^0}$ and \mbox{$\dd S = \frac{m}{\pi \s} \dd s \, \delta (s \cdot s + \s^2)\delta (p \cdot s)$}, with the energy $p^0$ on the mass shell and $\s^2 =\f34$, as 
\begin{equation}\label{eq:tensors}
N^\mu_{\rm eq} = -\f{\p^2 \chi}{\p \beta_\mu \p \xi}, \quad
T^{\mu \nu}_{\rm eq} = \f{\p^2 \chi}{\p \beta_\mu \p\beta_\nu},\quad
S_{\rm eq}^{\lambda \mu\nu} = -\f{\p^2 \chi}{\p \beta_\lambda \p\omega_{\mu \nu}}.
\end{equation}

Expansion up to the second order in the components of $\omega_{\mu \nu}$ and calculation of (\ref{eq:tensors}) yields
\begin{align}
N_{\rm eq}^\mu &= n u^{\mu}+n_{t}t^{\mu},\label{eq:n}\\
T^{\mu\nu}_{\rm eq} &= \varepsilon u^\mu u^\nu \!-\! P \Delta^{\mu \nu} 
+ \! P_{k\omega}\! (k^\mu k^\nu + \omega^\mu \omega ^\nu)\!+\! P_t (t^\mu u^\nu + t^\nu u^\mu),\label{eq:t}\\
S_{\rm eq}^{\lambda \mu \nu} &= u^\lambda \left[ A \left( k^\mu u^\nu - k^\nu u^\mu \right) + A_1 t^{\mu\nu} \right] \label{eq:s}\\
&+ \frac{A}{2} \left( t^{\lambda \mu} u^\nu - t^{\lambda \nu} u^\mu + \Delta^{\lambda \mu} k^\nu - \Delta^{\lambda \nu} k^\mu \right),\nonumber
\end{align}
where $\Delta^{\mu \nu} \equiv g^{\mu \nu} - u^\mu u^\nu$, and the six independent components of $\omega^{\mu \nu}$ are parametrized by 4-vectors $k^\mu$ and $\omega^\mu$,
\begin{equation}
\omega_{\alpha \beta} = k_\alpha u_\beta -k_\beta u_\alpha + \epsilon_{\alpha \beta \gamma \delta} u^\gamma \omega^\delta, \quad k^\mu u_\mu =0, \quad \omega^\mu u_\mu  = 0,
\end{equation}
\begin{equation}\label{eq:tt}
t_{\alpha \beta} = \epsilon_{\alpha \beta \gamma \delta} u^\gamma \omega^\delta, \qquad
t^{\mu} = t^{\mu \nu} k_{\nu} = \epsilon^{\mu \nu \alpha \beta} k_{\nu} u_{\alpha} \omega_{\beta}.
\end{equation}
The scalar coefficients multiplying the vectors and tensors on the RHS of (\ref{eq:n})--(\ref{eq:s}) are functions of $T, \,\mu, \,k^2, \,\omega^2$ \cite{Drogosz:2024gzv,Drogosz:2025ose}.

The equations of motion follow from the conservation laws,
\begin{equation}\label{eq:conservation}
\p_\mu N_{\rm eq}^\mu = 0, \quad
\p_\mu T_{\rm eq}^{\mu \nu} = 0, \quad
\p_\lambda S_{\rm eq}^{\lambda \mu \nu} = 0.
\end{equation}
The last equation is valid in the de Groot–van Leeuwen–van Weert (GLW) pseudogauge \cite{DeGroot:1980dk} (see also \cite{Speranza:2020ilk,Buzzegoli:2021wlg,Dey:2023hft,Drogosz:2024rbd,Dey:2025okr,Hontarenko:2025itd}). With this choice, the equilibrium energy--momentum tensor is symmetric, and separate spin conservation follows from conservation of angular momentum. Spin--orbit interactions are described by dissipative processes.

\subsection{Quantum spin description}

The second approach is based on the novel local equilibrium quantum Wigner function for spin-$1/2$ particles \cite{Bhadury:2025boe}
\begin{equation}\label{eq:wigner}
W^{\pm}(x,k) = \frac{1}{4m} \int \dd P \delta^{(4)} (k \mp p)(p_\mu \gamma^\mu \pm m)X^\pm (x,p) (p_\mu \gamma^\mu \pm m),
\end{equation}
with the spinor density matrix
\begin{equation}\label{eq:density}
X^\pm (x,p) = \exp \left[ \pm \xi(x) - \beta_\mu(x) p^\mu + \gamma_5 a_\mu(x,p) \gamma^\mu \right]
\end{equation}
and the four-vector $a_\mu (x,p)$ defined as
\begin{equation}\label{eq:a}
a_\mu(x,p) = - \frac{1}{4m} \epsilon_{\mu \nu \alpha \beta} \omega^{\alpha \beta}(x) p^\nu. 
\end{equation}
From the Wigner function (\ref{eq:wigner}), one can derive the macroscopic tensors in the way presented in \cite{DeGroot:1980dk}.
The transition to hydrodynamics follows Eqs.~(\ref{eq:tensors})--(\ref{eq:conservation}) but with the distribution function
\begin{equation}\label{eq:genqt}
\chi_{\rm qt}(x) = 4 \int \dd P \cosh \xi \exp(- p^\mu \beta_\mu) \cosh\sqrt{-a^2}.
\end{equation}
This section used the Boltzmann approximation; see \cite{Kar:2025qvj} for the recently derived Fermi--Dirac versions of Eqs.~(\ref{eq:density}) and (\ref{eq:genqt}).

\subsection{Similarity of the expressions}\label{sec:sim}

Although the approaches come from different starting points, the resulting conserved tensors and equations of motion are remarkably similar.
They are exactly the same at the second order in spin polarization, and the contributions of every higher order in spin differ only by known multiplicative numerical factors \cite{Drogosz:2025iyr}. Therefore, for practical purposes, one may discuss the two approaches together as effectively two derivations of a theory of spin hydrodynamics. Their mathematical structure is analogous (see Sec.~\ref{sec:dtt}), their application range was shown to cover the phenomenologically relevant parameter range \cite{Drogosz:2025ihp}, and in numerical computations, the difference between them becomes nonnegligible
only for very strong spin polarizations, likely stronger than those typical to heavy-ion experiments (compare Sec.~\ref{sec:boost-inv}).

\section{Recent progress}

\subsection{Spin hydrodynamics as a divergence-type theory}\label{sec:dtt}

The claim that spin hydrodynamics is suitable for numerical modeling of spin fluids was substantiated by the observation that it can be cast as a divergence-type theory (DTT).

We use a notation $N^{\lambda A}$ to denote any of the tensors $N^\lambda$, $T^{\lambda\mu}$, $S^{\lambda\mu\nu}$, that is, the multi-index $A$ can stand for one Lorentz index, two, or none, as the context requires. Then, the conservation laws can be written in a compact form,
\begin{equation}
\partial_\lambda N^{\lambda A} = 0, 
\end{equation}
or, equivalently, as
\begin{equation}\label{eq:dtt}
\quad M^{\lambda AB} \partial_\lambda \zeta_B  = 0, 
\end{equation}
where $\zeta_A$ can stand for any of $\xi$, $-\beta_\mu$, $\omega_{\mu\nu}$ treated as independent variables, and where the symbol $M^{\lambda A B}$ is defined as
\begin{equation}
    M^{\lambda AB} = \frac{\partial N^{\lambda A}}{\partial\zeta_B}
    = - \left(\frac{\partial^3 \chi}{\partial\zeta_B \partial\zeta_A \partial\beta_\lambda}\right).
\end{equation}
Now, if the four-vector
\begin{equation}
M^\lambda \equiv M^{\lambda AB} Z_A Z_B
\end{equation}
is future-oriented and timelike for any set of nonzero real \mbox{$Z_A = (Z, Z_\mu, Z_{\mu \nu})$}, then the equations (\ref{eq:dtt}) are symmetric hyperbolic, from which follows nonlinear causality and stability of the theory \cite{Geroch:1990bw, GEROCH1991394,Gavassino:2022roi,Abboud:2025shb}.

It was shown separately for the generating functions of the classical and quantum frameworks, for Fermi--Dirac and Boltzmann statistics, that this condition is fulfilled \cite{Bhadury:2025wuh}. This makes the theory suitable for numerical initial value problem simulations. It can be verified that the same condition is satisfied also for a finite-order truncation of the theory \cite{Drogosz:2026qbo}.

\subsection{Validation of the approximations: Fermi--Dirac vs.~Boltzmann, fourth order vs.~second order in spin polarization}\label{sec:boost-inv}

The Bjorken expansion \cite{Bjorken:1982qr}, owing to its its simplicity, has so far been the most frequently used geometry for numerically solving the spin hydrodynamics equations of motion \cite{Florkowski:2019qdp,Drogosz:2024lkx}.

The results validated using the Boltzmann approximation, in which the scalar coefficients that appear in the tensors (\ref{eq:n})--(\ref{eq:s}) contain only Bessel functions rather than 
functions defined by integrals that have to be computed numerically (preferably pre-computed, tabulated, and interpolated) \cite{Drogosz:2026qbo}.

Possibly more interesting corrections are brought by a fourth-order expansion in spin polarization \cite{Drogosz:prep}. In such an expansion, there appear in the energy--momentum tensor and the spin tensor additional terms that depend on components of $\omega^{\mu \nu}$ in new ways compared with (\ref{eq:n})--(\ref{eq:s}):
\begin{align}
T^{\mu \nu} &= \varepsilon u^\mu u^\nu - P_\Delta \Delta^{\mu \nu} + P_t (t^\mu u^\nu + t^\nu u^\mu) + P_k k^\mu k^\nu\nn\\ 
&+ P_\omega \omega^\mu \omega^\nu + P_{\omega k} (k^\mu \omega^\nu + k^\nu \omega^\mu),\label{tform}\\
\begin{split}\label{sform}
S^{\lambda \mu \nu} &= u^\lambda \big( F_k (k^\mu u^\nu - k^\nu u^\mu) + F_\omega (\omega^\mu u^\nu - \omega^\nu u^\mu) + F_t t^{\mu \nu}\\ 
&+ F_{kt} (t^\mu k^\nu - t^\nu k^\mu)  \big) + F_{\Delta k} (\Delta^{\lambda \mu} k^\nu - \Delta^{\lambda \nu} k^\mu)\\
& + F_{\Delta \omega} (\Delta^{\lambda \mu} \omega^\nu - \Delta^{\lambda \nu} \omega^\mu) + F_{\omega k} \omega^\lambda (k^\mu \omega^\nu - k^\nu \omega^\mu)\\
&+ F_{tk} t^\lambda (k^\mu u^\nu - k^\nu u^\mu) + F_{tu} (t^{\lambda \mu} u^\nu - t^{\lambda \nu} u^\mu) + F_{tt} t^\lambda t^{\mu \nu}.
\end{split}
\end{align}
Additionally, the scalar coefficients of the high-order corrections differ between the classical and the quantum approaches (compare Sec.~\ref{sec:sim}), so the numerical simulation results become the first practical distinction between the two.

Preliminary results show that in boost-invariant transversely homogeneous simulations, the numerical difference in spin evolution between expansions to the second and the fourth order in the spin polarization tensor is small except for very high initial spin polarizations \cite{Drogosz:prep}, and the difference between the two frameworks is a few times smaller still. In practice using the Boltzmann approximations and expansions up to the second order in spin polarization, where the frameworks are the same, will likely be sufficient.

Results in a boost-invariant transversely homogeneous system
with spin polarization parallel to the boost axis showed formation of singularities in finite time for large initial spin polarization values \cite{Drogosz:2024lkx,Drogosz:2026qbo}. In fact, finite-time blow-up has been found to happen in simulations of relativistic hydrodynamics in various theories and geometries (see \cite{Montes:2023dex,Bemfica:2025gws, Keeble:2025bkc} for recent examples).
Nevertheless, our analysis suggests that in the abovementioned longitudinal case it is likely an artifact of the specific very restrictive geometrical configuration, and it ought to be less likely to occur in simulations performed within more realistic geometries \cite{Drogosz:2026qbo,Drogosz:prep}. Interestingly, in this restictive case, inclusion of fourth-order corrections helps to some extent against the formation of singularities, delaying it for a wide range of initial spin polarizations, and making it a plausible hypothesis that the nontruncated theory would be even more robust \cite{Drogosz:prep}.

\subsection{A step toward simulations in more general geometries}\label{sec:bics}

The symmetry reductions make the simulations of boost-invariant transversely homogeneous expansions in Sec.~\ref{sec:boost-inv} effectively $0\!+\!1$-dimensional. The first step taken toward more realistic systems (compare \cite{Singh:2024cub,Sapna:2025yss}) was to consider a boost-invariant cylindrically symmetric expansion, where dependence of the hydrodynamic variables and spin on the radial coordinate is allowed to be nontrivial \cite{Drogosz:2026egr}.
The radial expansion leads to equations of motion that are more coupled than in the transversely homogeneous case.
Unlike in previous hydrodynamic simulations assuming Gubser flow \cite{Singh:2020rht}, there is no inconsistency of combining a conformal background (massless limit) with spin dynamics of massive particles, and the solution behavior at radial distance approaching zero is regular.

\subsection{Dissipation and spin--orbit interaction}

As mentioned in Sec.~\ref{sec:classical} and described in more detail in \cite{Drogosz:2024gzv}, one way to introduce spin--orbit interactions and close-to-equilibrium processes is to add an antisymmetric part to the energy--momentum tensor (another way is to add nonequilibrium terms to the spin tensor itself). A recent work \cite{Drogosz:2026yrt} investigates the effect of the six components of the antisymmetric part $T^{\mu\nu}$, with entropy production defined either within the Israel--Stewart formalism \cite{Israel:1976efz,Israel:1979wp} or the Navier--Stokes limit. 
It shows that the structure of the resulting equations of motion is problematic within the Navier--Stokes approximation, as they gain higher-order time derivatives, while the Israel--Stewart approach is free of such issues. In numerical simulations (in the same geometries as in Secs.~\ref{sec:boost-inv} and \ref{sec:bics}),  spin--orbit interactions drove the spin polarization tensor $\omega_{\mu \nu}$ towards thermal vorticity $\varpi_{\mu \nu} = \frac{1}{2} (\p_{\nu} \beta_{\mu} - \p_\mu \beta_\nu)$.

\subsection{Extension to spin one}

A recent diptych of papers defined local equilibrium, the spin density matrix, and the Wigner function for massive spin-1 particles obeying Boltzmann statistics \cite{Florkowski:2026ofs}
and extended that construction to Bose--Einstein statistics \cite{Kar:2026xsg}.

The hydrodynamic tensors in a Klein--Gordon version, a spin-one analog of the GLW pseudogauge \cite{Weickgenannt:2022jes}, take the forms 
\begin{align}
T^{\mu \nu}(x) &= \int \dd P \, p^\mu \, p^\nu \, (g_- + g_0 + g_+),\\
S^{\lambda \mu \nu}(x) &= \frac{1}{m} \int \dd P \, p^\mu \, \frac{g_+ - g_-}{\sqrt{-a^2}} \epsilon^{\mu \nu \alpha \beta} \, a_\alpha \, p_\beta,
\end{align}
where the distribution functions $g$ (whose subscripts denote the spin states $\ket{1,-1}$, $\ket{1,0}$, $\ket{1,1}$ in the basis determined by the direction of $\mathbf{a}_*$, the three-vector that corresponds in the particle rest frame to $a^\mu=(0,\mathbf{a}_*)$, see Eq.~(\ref{eq:a})) are defined through
\begin{equation}
g_- = g(p^\mu \beta_\mu + \sqrt{-a^2}), \quad g_0 = g(p^\mu\beta_\mu), \quad g_+ = g(p^\mu \beta_\nu - \sqrt{-a^2}),
\end{equation}
and for the functions $g(y)$ one should take \mbox{$g_{B}(y) = \exp(-y)$} in the Boltzmann case and the Bose function \mbox{$g_{BE}(y) \equiv (\exp{y}-1)^{-1}$} in the Bose--Einstein case.

Remarkably, the macroscopic tensors have identical structure as for spin $1/2$, Eqs.~(\ref{eq:t}) and (\ref{eq:s}), only differring, due to different counts of spin states, by constant factors that multiply the scalar coefficients. They also satisfy the same generalized thermodynamic relations when a suitable additional particle current $\mathcal{N}^\mu$ is introduced \cite{Florkowski:2024bfw,Kar:2026xsg}. It is also the generating function of the theory, and the divergence-type theory formulation (Sec.~\ref{sec:dtt}) and the consequent nonlinear causality and stability carry over to the spin-one case as well \cite{Kar:2026xsg}. Thus, the structure of perfect spin hydrodynamics is universal for \mbox{spin-$1/2$} and \mbox{spin-1 particles}. 

\section{Summary and outlook}
 
Recent developments corroborated our
understanding of spin hydrodynamics as a unified framework for description of spin fluids formed by particles of spin 1/2 or spin 1, with structure of a divergence-type theory and with universal generalized thermodynamic relations. The macroscopic energy--momentum and spin tensors have forms independent of spin value and
underlying particle statistics, and the differences are in scalar multipliers.

The approximations, such as using the classical (Boltzmann) instead of quantum statistics
and using a truncation of the theory expanded in the spin polarization, have been tested, and it appears that the simplifications are justified for parameter ranges typical to heavy-ion collisions.

The addition of dissipative terms to the energy--momentum tensor (dissipative terms in the spin tensor are a possible next step in that research direction) resulted in physically plausible evolution, with the spin polarization tensor tending towards thermal vorticity.

Primary tests of spin hydrodynamics and its usefulness will consist in more realistic numerical simulations
that can be compared with experimental data.

\section*{Acknowledgments}
Z.~D.~thanks Wojciech Florkowski for useful comments. This work was supported in part by the National Science Centre (NCN), Poland, Grant No.~2022/47/B/ST2/01372.
Z.~D.~acknowledges support from the World Premier International Research Center Initiative (WPI) under MEXT, Japan.

\end{document}